\documentclass[ reprint,
 amsmath,amssymb,
 aps,
 pra,
]{revtex4-2}

\usepackage{graphicx}
\usepackage{dcolumn}
\usepackage{bm}

\usepackage{hyperref}
\usepackage[capitalize]{cleveref}

\usepackage{amsmath, amsfonts, amssymb, amsthm, color,braket,xspace,booktabs}

\newcommand{\pflip}{P_{\text{flip}}}
\newcommand{\pbell}{p_{\text{Bell}}}
\newcommand{\praw}{p_{\text{raw}}}
\newcommand{\rraw}{R_\text{raw}}

\newcommand{\pauli}{{P}}
\newcommand{\ms}{{m_{s}}}
\newcommand{\code}[1]{\ensuremath{\mathrm{Q{#1}}}\xspace}
\newcommand{\tsec}{t_{\text{SEC}}}

\newcommand{\conf}[4]{{#1}\times\code{#2}+{#3}\times\text{#4}}

\newcommand{\mlk}{m_{l,k}}
\begin{document}

\title{A Distributed Fault-Tolerant Quantum Computing Architecture Matching Monolithic Running Times}

\author{Aharon Brodutch, Andrii Maksymov, Dhruv Devulapalli, Jeremy Sage, John Chiaverini, Nicolas Delfosse}

\affiliation{
 IonQ Inc. 
}
\date{\today}

\begin{abstract}
A distributed quantum computer is composed of  modules that can be fabricated, tested and replaced independently, but distributing entanglement between them can slow down quantum algorithms.
We present a distributed architecture for fault-tolerant quantum computing with trapped ions based on the walking cat architecture (WCA). 
We show that quantum Hamiltonian simulation circuits with 418 logical qubits can be executed over 19 modules with the same expected runtime as the monolithic WCA, using Bell states with 97.6\% fidelity and entanglement distribution rates of 2.1~kHz per module, close to experimentally demonstrated values.
\end{abstract}

\maketitle

Although quantum computing applications running on tens of thousands of physical qubits have been identified~\cite{webster2026pinnacle, cain2026shor, haner2026computing, akahoshi2025compilation, ismail2026transversal, kanasugi2026enabling, khan2026architecting, patil2026platform}, other applications may require millions of physical qubits~\cite{dalzell2025quantum, beverland2022assessing, babbush2026grand}.
A monolithic device is likely to encounter limits that a single substrate, vacuum system, or cryostat cannot accommodate. Several challenges underpin these limitations; for example, fabrication yield, control wiring and heat dissipation become more difficult as the number of qubits increases. Successfully reaching practical quantum processor scales requires surmounting such barriers.

Distributed architectures are one promising approach to addressing the challenges faced by monolithic scaling. A distributed system is one that can be assembled from subsystems that can be fabricated, tested, and replaced independently.
In these architectures, quantum processing units (QPUs) with a fixed size and complexity share entanglement, and the element that distributes this non-local resource determines whether the architecture scales efficiently \cite{Awschalom_2021, monroe2014large}. This element can take several physical forms. Distinct QPUs can be linked by optical photons emitted directly by the qubits, as in trapped-ion and neutral-atom systems \cite{stephenson2020high,Awschalom_2021,main2025distributed, hartung2026quantum,o2024fast}. 
Alternatively, in a 2.5D chiplet approach, QPUs are tiled closely, such that the native qubits themselves cross the inter-QPU boundary: ion-trap chips with electrodes extending to a precisely defined edge allow ions to be shuttled deterministically from one chip to the next, extending the quantum charge-coupled device architecture~\cite{kielpinski2002architecture, wineland1998experimental} across chip boundaries at rates orders of magnitude faster than qubit decoherence \cite{akhtar2023high}.

In each case, the standard mechanism for relaying quantum information between QPUs is a shared Bell state consumed by teleportation, or a remote gate together with classical communication, so the fidelity and generation rate of inter-QPU Bell states are the metrics that determine performance. These two metrics can be traded against each other. The 97\% state-of-the-art fidelity for photon-mediated Bell states in trapped ions \cite{saha2025highfidelity} can be raised by entanglement distillation, at the cost of discarding some Bell states.  Conversely, a rate deficit can be overcome by multiplexing many parallel interconnect channels \cite{knollmann2026remoteentanglementneedbottleneck, knollmann2024integrated} at the cost of increased hardware complexity \cite{knollmann2026remoteentanglementneedbottleneck}, which may reduce fidelity. Recent demonstrations suggest that links with fidelities above 97\% and rates of 1~kHz should be achievable in the near future,  without multiplexing, using optical interconnects~\cite{hartung2026quantum, saha2025highfidelity} or through shuttling~\cite{akhtar2023high}.

Previous work on distributed fault-tolerant quantum computing includes quantum error correction codes spanning a few small QPUs with non-local stabilizer measurements~\cite{nickerson2014freely, strikis2023quantum, tham2025distributed, sutcliffe2025distributed, chandra2026distributed, higgott2026low},
non-local logical operations between QPUs \cite{ramette2024fault,stack2026transversal,haug2025lattice,oi2006scalable},
compiler optimizations~\cite{tham2022quantum, ferrari2021compiler, liu2026assessing},
distributed architectures~\cite{monroe2014large, yoder2025tour}
and resource estimations
\cite{monroe2014large, yoder2025tour, xue2026factoring,filippov2025architecting,kobayashi2026feasibility, marqversen2026fault, liu2026remote, higgott2026low}.
In this work we introduce a distributed version of the walking cat architecture (WCA) \cite{tripier2026fault} where each QPU includes many quantum low-density parity-check (LDPC) code blocks. Logical operations between QPUs are performed using a non-local version of the WCA's logical measurement primitive, allowing for logical measurements between arbitrary pairs of blocks in two connected QPUs.
The only extra component needed in the distributed WCA is a non-local Bell factory distributing and distilling Bell states and no bridge is required to connect LDPC blocks~\cite{yoder2025tour}.

In the regime where no entanglement distillation is needed, a non-local logical measurement between two distance-9 LDPC codes of the distributed WCA consumes an average of about 25 Bell states to reach a logical error rate below $10^{-10}$, assuming the WCA noise model with physical error rate $p=10^{-4}$.
At the same minimum distance, non-local logical measurements in surface codes consume between $d^2 = 81$ and $2d^2=162$ Bell states~\cite{ramette2024fault, sinclair2025fault, stack2026transversal}.
The tour de gross architecture \cite{yoder2025tour} connects two gross codes using 210 Bell states per logical measurement (21 Bell states per syndrome round over 10 rounds) with an error rate of $\approx 10^{-7.3}$ at $p=10^{-4}$ (see Table~2 in~\cite{yoder2025tour}).
When the fidelity of raw Bell states is not sufficient, we use the DEJMPS protocol, selected for its simplicity, to distill entanglement~\cite{deutsch1996quantum}.
Tradeoffs between different entanglement distillation strategies are analyzed in~\cite{pattison2025constant, marqversen2026fault, ataides2025constant, liu2026remote, schmidt2026resource, knollmann2026remoteentanglementneedbottleneck, menssen2026strategic}.

\begin{figure*}
    \centering
    \includegraphics[width=1\linewidth]{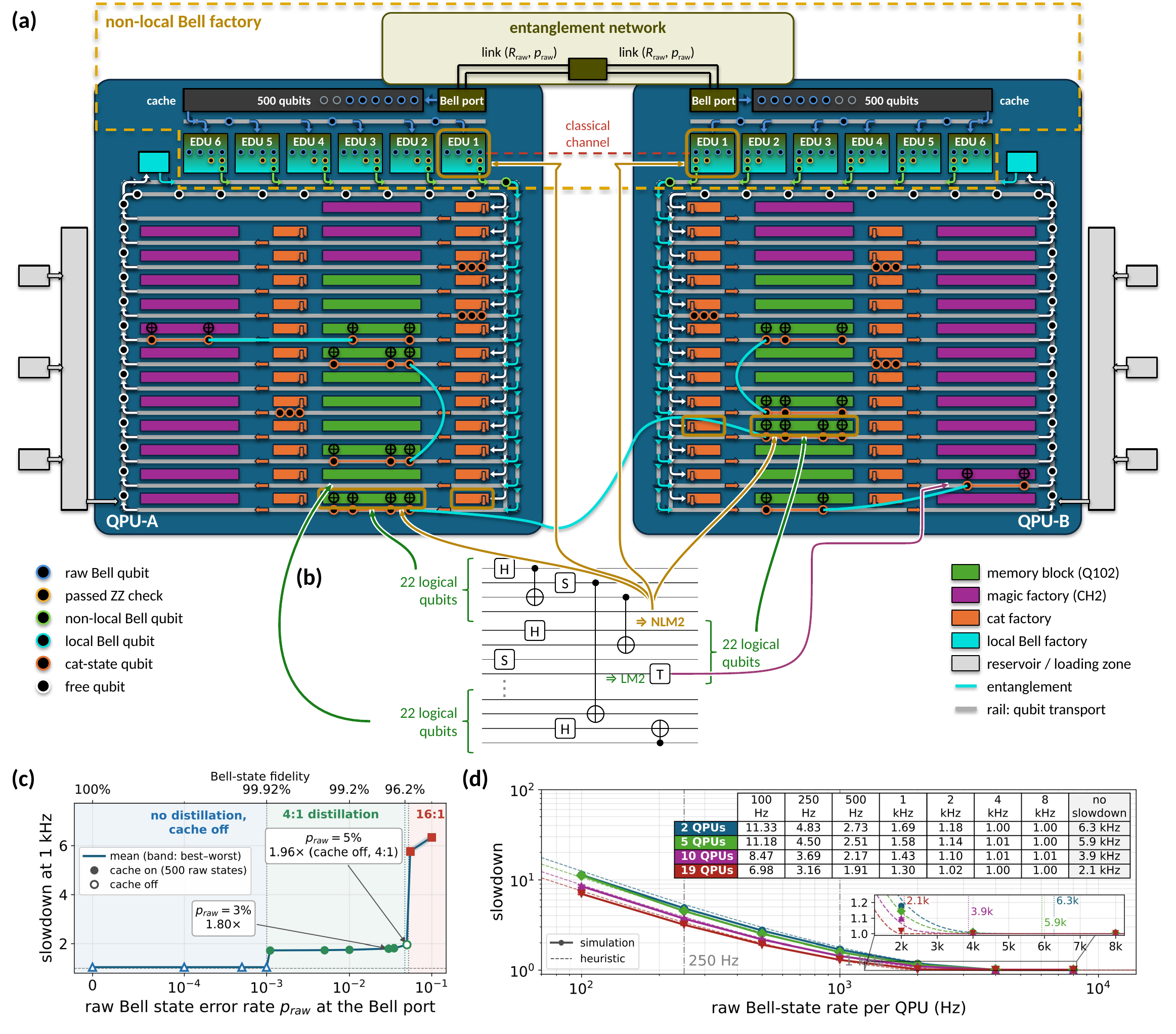}
    \caption{A distributed WCA. (a) The 2-QPU configuration of \cref{tab:hardware}. A non-local Bell factory is added to two WCA QPUs. The non-local Bell factory is composed of an entanglement network, Bell ports, caches and entanglement distillation units (EDUs). Highlighted components are involved in one example NLM2 operation. Component placement and qubit transport lanes are illustrative.
    (b) Logical code block assignment from the circuit to the QPUs. Note that in practice the operations are further reduced to the logical instruction set before block assignment. 
    (c) Sensitivity of the runtime to raw Bell state fidelity at the Bell port (for two QPUs and $\rraw=1$~kHz). In some cases, the Bell cache is bypassed to remove the impact of decoherence. Fidelity, $F=1-0.8\praw$, is indicated above the plot. 
    (d) Performance of the different QPU configurations in \cref{tab:hardware} in terms of runtime compared to the monolithic case (baseline) as a function of $\rraw$. 
    Dashed curves and no-slowdown results in (d) and data points in (c) use heuristics; data points in (d) are based on SEC-by-SEC simulations (see \cref{app:policy}). Error bars span the best and worst performance over the ten circuits. State-of-the-art demonstrated rates \cite{hartung2026quantum,o2024fast} are indicated by vertical dashed lines.}
    \label{fig:large}
\end{figure*}

Furthermore, we estimate the requirements and execution time overhead for compiled circuits with hundreds of logical qubits (\cref{fig:large}). 
In particular, quantum Hamiltonian simulation circuits over 418 logical qubits can be executed in a distributed WCA using Bell states with $3\%$ depolarizing noise and a Bell state generation rate of 1~kHz with a slowdown of only $1.3\times$ to $1.7 \times$ compared to the monolithic WCA.

{\bf The WCA} is a fault-tolerant quantum computing architecture based on quantum LDPC codes and moving qubits \cite{tripier2026fault}. The components of the architecture are shown in \cref{fig:large}(a). The work presented below is relevant for all possible WCA configurations, but we focus on an example using a [[102,22,9]] code (Q102) for the memory and a [[54,2,10]] code for magic state factories called CH2. Cat factories are used to generate physical cat states, to be used for logical measurements, and (local) Bell factories are used to generate physical Bell states which are subsequently used to stitch cat states into larger cat states. The stitched cat states are used to perform logical Pauli measurements with support in two different code blocks. These measurements, called LM2, are the main interest of this work. Below we describe the in-block (LM1) and inter-block (LM2) measurements in more detail.  Other instructions that constitute the logical instruction set are described in \cite{tripier2026fault}. 

{\bf Logical measurements:} We now review the LM2 operations, cat-based measurements and cat-state stitching, which we will later extend to a non-local scenario. Logical measurements are performed by finding a physical Pauli string $\pauli$ that represents the logical operator to measure and using a cat state of the same weight as $\pauli$ to perform a sequence of cat-based measurements \cite{shor1996fault}. Each cat-based measurement is implemented as follows: 
A controlled-$X$, -$Y$ or -$Z$ gate is applied from one qubit of the cat state for each of the respective $X$, $Y$ or $Z$ terms in $\pauli$.  The outcome is encoded in the phase of the cat state.  All cat state qubits are measured in the $X$ basis, and the parity of the results is interpreted as the outcome of the cat-based measurement. The weight of the cat state determines the maximal weight of a physical $\pauli$ that can be measured. For Q102 we can cap the weight of $\pauli$ at $30$. The cat factories are designed so that the errors in the cat state are independent with rate $p$ up to the target precision $\epsilon$.  

A $Z$ error in the cat state or an odd number of errors in the final measurements will result in an incorrect cat-based measurement outcome, a {\em flip}, which occurs with probability $\pflip$.
To reduce the probability of a logical error we repeat the cat-based measurement $r_v$ times and use majority vote for the outcome. This implies a measurement time of $r_v$ syndrome extraction cycles (SECs). 
We use Viterbi measurements in which $r_v$ is adjusted dynamically according to the cat-based measurement outcomes so that the logical measurement stops as soon as the probability of an incorrect logical measurement outcome is below our target precision $\epsilon=10^{-10}$.  

Performing an LM2 requires a cat state that is distributed over the two target blocks. Since each block has its own dedicated cat factory, we stitch the two cat states $C_1$ and $C_2$ of weight $w_1$ and $w_2$ into one large cat state of weight $w=w_1+w_2$ using $\ms$ Bell states, each with error rate $\pbell$ defined here as the larger of the bit-flip and phase-flip probabilities for the Bell state. Each Bell state is used to perform a $ZZ$ measurement on one qubit from $C_1$ and one qubit from $C_2$. Under ideal conditions the $ZZ$ measurements should all return the same result and the two cat states are merged into a single cat state of combined weight, $w$, up to a known $X$ correction on all qubits in $C_1$. To reduce the probability of an error, we reject all merged cat states unless all the results of the $ZZ$ measurements agree. In  \cref{app:stitch} we provide simulations and  heuristics for the error in the stitched cat state. We also show that the rejection rate is linear in $\ms \pbell$ and that $\ms$ is logarithmic in $1/\epsilon$. For $\pbell = 10^{-3}$ we need $\ms=4$.  

{\bf The distributed WCA} requires an additional component, a {\em non-local Bell factory} that produces {\em non-local Bell states} which enable {\em non-local LM2} (NLM2) operations between blocks in different QPUs. Each QPU in the distributed WCA has the same components as the WCA as well as additional sub-components of the non-local Bell factory. This is a distributed component with the following sub-components: an {\em entanglement network} (shared among all QPUs), {\em Bell ports}, {\em Bell caches}, and {\em entanglement distillation units} (EDUs). The entanglement network generates raw Bell states and sends the raw {\em Bell qubits} (the two qubits that make up the Bell state) to different Bell ports which are localized in each QPU. The entanglement network is composed of one {\em link} per QPU. These can be dynamically reconfigured in pairs so that each pair of links distributes a raw Bell state to the two corresponding Bell ports. Each link is characterized by $\rraw$, the rate at which raw Bell qubits arrive at the port, and $\praw$, the two-qubit depolarizing error rate for the raw Bell states. Bell states are distributed according to the policy in \cref{app:policy}. We use a uniform configuration where all links are the same, but note that it is possible to modify the architecture for links that have different $\rraw$ and $\praw$ for different pairs of Bell ports.  

The Bell ports send the raw Bell qubits to the Bell cache. Raw Bell states arrive at the port with $\praw \le 3\%$, and can decohere to $\praw \le 5\%$ during storage without requiring additional distillation rounds in the entanglement distillation units described below (and in \cref{app:dist}).  The maximal size of the Bell cache is capped by the idle noise rate and the expected wait time so that raw Bell states cannot exceed 5\% error probability before distillation (see \cref{app:policy} and \cref{fig:large} c). The policy for raw Bell state allocation and storage is given in  \cref{app:policy}.
To counter loss and leakage, we use  one-qubit teleportation with leakage and loss checks as in \cite{tripier2026fault} to transfer qubits from the cache to the entanglement distillation unit (see \cref{app:dist}). 

Different distillation protocols can be used to maximize yield or reduce the physical footprint. We use a pipelined version of the DEJMPS protocol \cite{deutsch1996quantum} which is simple, well known, uses a small number of gates, and is efficient for a small number of qubits.  Distillation is a non-local process that involves two EDUs in different QPUs and classical communication to coordinate the distillation.
Each pair of EDUs uses an average of $ 4.3 \ms $ ($4.5\ms$) raw Bell states with $\praw = 3\%$ ($5\%$) to distill $\ms$ non-local Bell states with $\pbell < 10^{-3}$ in less than a single SEC (see \cref{app:dist} for details). The time budget includes the one-qubit teleportation step to transfer the raw Bell state into the EDU which holds $\lceil 4.3 \ms \rceil =18$ qubits that are used in the 4:1 distillation procedure. 

{\bf NLM2:}  We now describe how non-local Bell states are used to enable NLM2 operations. The NLM2 is the only additional logical instruction we need to go from the WCA to a distributed WCA. It works in the same way as the LM2, but the cat state is stitched across the two blocks in separate QPUs using the non-local Bell states and coordination is done using a classical communication channel. 

\begin{figure}
    \centering
    \includegraphics[width=0.99\linewidth]{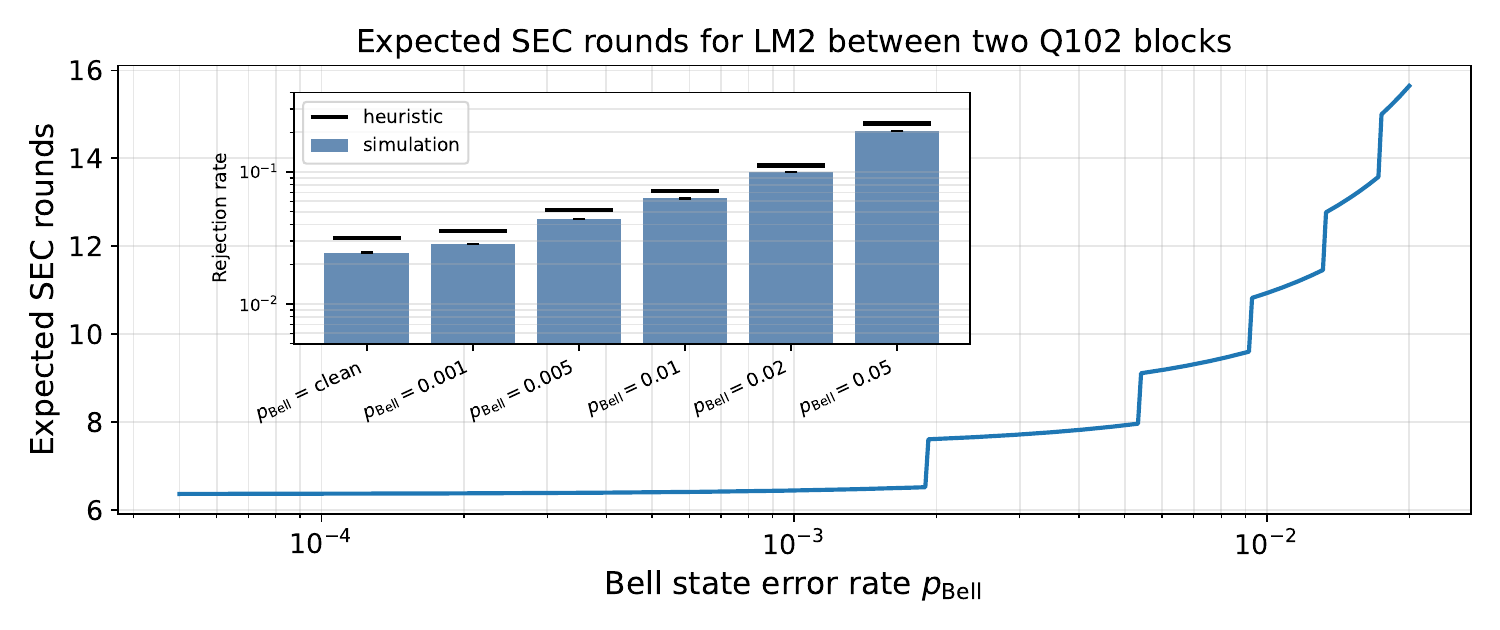}
    \caption{The rejection rate for the stitched cat state (inset) and the number of SECs for a Viterbi measurement (outer plot). At $\pbell \le 10^{-3}$, the values are similar to the clean case. The expected number of SECs in the outer figure is calculated using the heuristics in \cite{tripier2026fault}. 
    \label{fig:viterbi}}
\end{figure}

Our stitching requirements ensure that the only significant difference between LM2 and NLM2 is the number of SECs for the Viterbi measurements. This is a function of $\pflip$ and the rejection rate during stitching, both of which depend on $\pbell$, $w$ and $p$. As we can see in \cref{fig:viterbi} the Viterbi measurement is not very sensitive to small changes in $\pbell$ as long as its contribution to $\pflip$ is small (see \cref{app:viterbi} for more details). For our example, at $\pbell=10^{-3}$ we need an average of $\approx 6.3$ SECs per LM2 and NLM2. This gives an average requirement of $6.3\times 4 \times 4.3 \approx 108$ raw Bell states per NLM2. 

{\bf Example:} We benchmark the architecture using circuits compiled for various distributed configurations using Q102 memory blocks and CH2 factories as shown in \cref{tab:hardware}. The results are shown in \cref{fig:large}(c) and (d). 

 We use ten circuits, each representing a sixth-order Trotter step of a disordered Heisenberg Hamiltonian~\cite{tripier2026fault} on a different degree-seven random regular graph with 266 sites. The circuits were initially compiled to a monolithic architecture with 20 Q102 blocks using the WCA instruction set. In practice only 19 Q102 blocks are needed. The compiled circuits require 156,175--161,237 layers. We assign logical code blocks to QPUs so that we minimize the number of CH2 factories per QPU and the number of NLM2 operations globally. Minimizing CH2 factories is achieved by finding code-block assignments that minimize the peak magic state consumption per QPU at any layer. We then minimize the number of NLM2 operations under this constraint. In practice, we use an exhaustive search for the 2-QPU case, and simulated annealing to search for a minimum in the  5- and 10-QPU cases. We keep all QPUs identical and use the smallest number of CH2 factories that prevents stalls.

\begin{table}[t]
  \centering
     \begin{tabular}{@{}r| rrrrr|c@{}}
    \hline
         & \multicolumn{5}{c|}{QPU configuration} & \\
    QPUs & Q102 & CH2 & EDUs & Cache & Qubits & Total qubits \\
    \hline
     1 & 19 & 20 & -- &  -- & 14{,}979 & 14{,}979 \\
     2 & 10 & 15 &  6 & 500 &  9{,}910 & 19{,}820 \\
     5 &  4 &  8 &  4 & 200 &  4{,}656 & 23{,}280 \\
    10 &  2 &  4 &  2 & 100 &  2{,}404 & 24{,}040 \\
    19 &  1 &  2 &  1 &  50 &  1{,}296 & 24{,}624 \\
    \hline
  \end{tabular}
  \caption{Hardware configurations used in the example.}
  \label{tab:hardware}
\end{table}

The  configurations in \cref{tab:hardware} use the same qubit count assumptions as the $\conf{10}{102}{10}{CH2}$ configuration of \cite{tripier2026fault} (with a 200-qubit reservoir per QPU). An additional overhead for the cache and EDUs is included. The cache is allocated 50 qubits for each Q102 block. Using  $\mlk$ to denote the number of NLM2s for QPU $k$ in layer $l$, we assign $\max_{l,k}\mlk$
EDUs per QPU, so that we can distill enough non-local Bell states for the most demanding layer (in practice one 2-QPU circuit has six layers with excess demand). In general it may be possible to reduce the number of EDUs to account for $\rraw$ and the size of the cache. 

We note that as the size of the QPU decreases, it is more difficult to pipeline the magic state production, so the total number of factories increases and we eventually end up with  two CH2 factories per Q102 block.  This ratio is the limit at which the Q102 blocks cannot consume magic states faster than they are produced and pipelined.

 \cref{fig:large}(d) shows how the different configurations compare to the monolithic configuration in terms of total running time for a circuit.  Dashed curves represent a simplified simulation based on a deterministic-operation heuristic and the solid curves represent a SEC-by-SEC simulation (both described in \cref{app:policy}). 
 The minimal rate required for no slowdown (vertical dotted lines in the inset) decreases as the number of QPUs grows, and goes from 6.3~kHz for two QPUs to 2.1~kHz for 19 QPUs. To get an intuition on these values we can examine the hypothetical no-cache scenario (see  \cref{app:nocache} for more details). In that scenario, the $108 \times \max_{l,k}\mlk$ raw Bell states for the most demanding layer need to arrive at the port within one layer time (49.5~ms, see \cref{app:viterbi}).  
 For the circuits considered in the $\{2,5,10,19\}$-QPU configurations $\max_{l,k}\mlk =\{6,4,2,1\}$ respectively (one reaches 7 at 2-QPU).

 In the slow-link regime there are two edge cases, no cache and infinite cache. If there is no cache, the total circuit execution time approaches $108\sum_l\max_k\mlk/\rraw + C $  where $C$ is a constant that accounts for layers with no NLM2 operations and is upper bounded by the monolithic execution time. For an infinite cache, the total time to execute the circuit approaches $108\max_k\sum_l\mlk/\rraw +C$. In \cref{fig:large}(d) performance asymptotes somewhere between these two limits. 
 
{\bf In the general case,} the raw Bell state generation requirement per SEC does not depend on the size of the blocks and increases like $\log(1/\epsilon)$, accounting for the increase in $\ms$. The time for NLM2 is approximately the same as LM2 and both meet the target precision.  The main difference between different hardware configurations and different circuits is therefore going to be the number of NLM2 operations at each QPU at each layer. A rough circuit-independent bound on this value is the number of possible NLM2 operations in a QPU (which in our case is the number of Q102 blocks). In our example this bound is saturated in all cases except for two QPUs. 

{\bf Conclusions:} The distributed walking cat architecture can be used in the same way and with the same performance as the walking cat architecture with relatively low requirements on entanglement generation. The requirements can be significantly relaxed when we consider real circuits and allow for some slowdown in execution. We used Hamiltonian simulation circuits to benchmark the architecture, comparing four different distributed configurations with a monolithic WCA configuration (see \cref{tab:hardware}).  The slowdown at expected near-term link performance of 1~kHz and $3\%$ error rate ranged from $1.7\times$ (2-QPU) to $1.3\times$ (19-QPU).  We note that performance can be improved with a larger cache and a better compiler. In particular, compiling directly for a distributed architecture, rather than assigning qubits in a circuit compiled for a monolithic architecture, can have significant advantages \cite{tham2022quantum}. In terms of qubit counts, we see that the monolithic and 2-QPU configurations require fewer CH2 factories and EDUs (globally) than the other configurations (see \cref{tab:hardware}). The requirements saturate when peak consumption at a single QPU matches the theoretical maximum.  

The architecture itself can be modified to any of the WCA configurations and beyond. Any change in the raw Bell state error rate, or error mechanism, or any change in the distillation protocol might change the expected number of raw Bell states per non-local Bell state ({\em e.g.} \cref{fig:large} c). Changes to the local noise will not significantly impact the performance of the distributed WCA compared to the WCA with the same local noise mechanisms, as long as $\pbell \le 10p$. However, it is reasonable to expect better control on smaller QPUs, providing an advantage for the distributed WCA. In light of this, our results support a distributed approach that favors entanglement distribution between well-behaved QPUs over large monolithic devices. 

Finally, although we benchmarked the distributed WCA on Hamiltonian simulation circuits, it could find applications in other areas such as cryptanalysis~\cite{haner2026computing, khattar2026quantumattacksellipticcurve, xue2026factoring} and Monte Carlo integration~\cite{oshio2025near}.

\begin{acknowledgments}
We thank Johannes Borregaard, Edwin Tham and John Gamble for helpful discussions. 
\end{acknowledgments}

\bibliography{distwca}
\appendix

\section{The moving qubit model}\label[appendix]{app:moving}

Throughout the work presented here we use the moving qubit model which is described in detail in \cite{tripier2026fault}.  It defines both our error model and the qubit connectivity within a QPU. In the error model, all operations are followed by depolarizing noise on the support of the operation with the following rates: $p$ for two-qubit gates, $p/10$ for one-qubit operations (gates and reset), and $p/100$ for an idle qubit. All operations take a single physical operation cycle (POC) and each qubit can leak or be lost with rate $p/10$ and $p/1000$ per POC, respectively. We further assume that measurement outcomes can have a bit-flip error rate of $p/10$. In the concrete example we use $p=10^{-4}$ and set the POC time to be 200~$\mu$s. This implies an idle noise rate of $0.5\%$ per qubit per second. Furthermore, the syndrome extraction cycle on Q102 takes $\tsec = 6.74$~ms or 33.7 POCs  and each CH2 factory can inject up to 12 magic states per second~\cite{tripier2026fault}. 

In terms of connectivity, the qubits are laid out on a grid and only nearest-neighbor qubits can interact. It is possible to transport qubits between adjacent sites in $1/20$ POC time. We note that one big advantage of moving qubits is that transport is relatively fast and relatively noise free. Long-range transport in the WCA is restricted to Bell states that can move across $\approx 674$ sites in one SEC with a noise rate of $\approx 3.4\times 10^{-5}$ per SEC. Note that this is sufficient to cross a QPU with 10,000 sites in a square grid in under one SEC, so we can safely assume that Bell states can reach any cat factory quickly and ignore the Bell state transport noise in the simulations below.

\section{Stitching} \label[appendix]{app:stitch}

\begin{figure}[h]
    \centering

    (a)
    
    \includegraphics[width=0.99\linewidth]{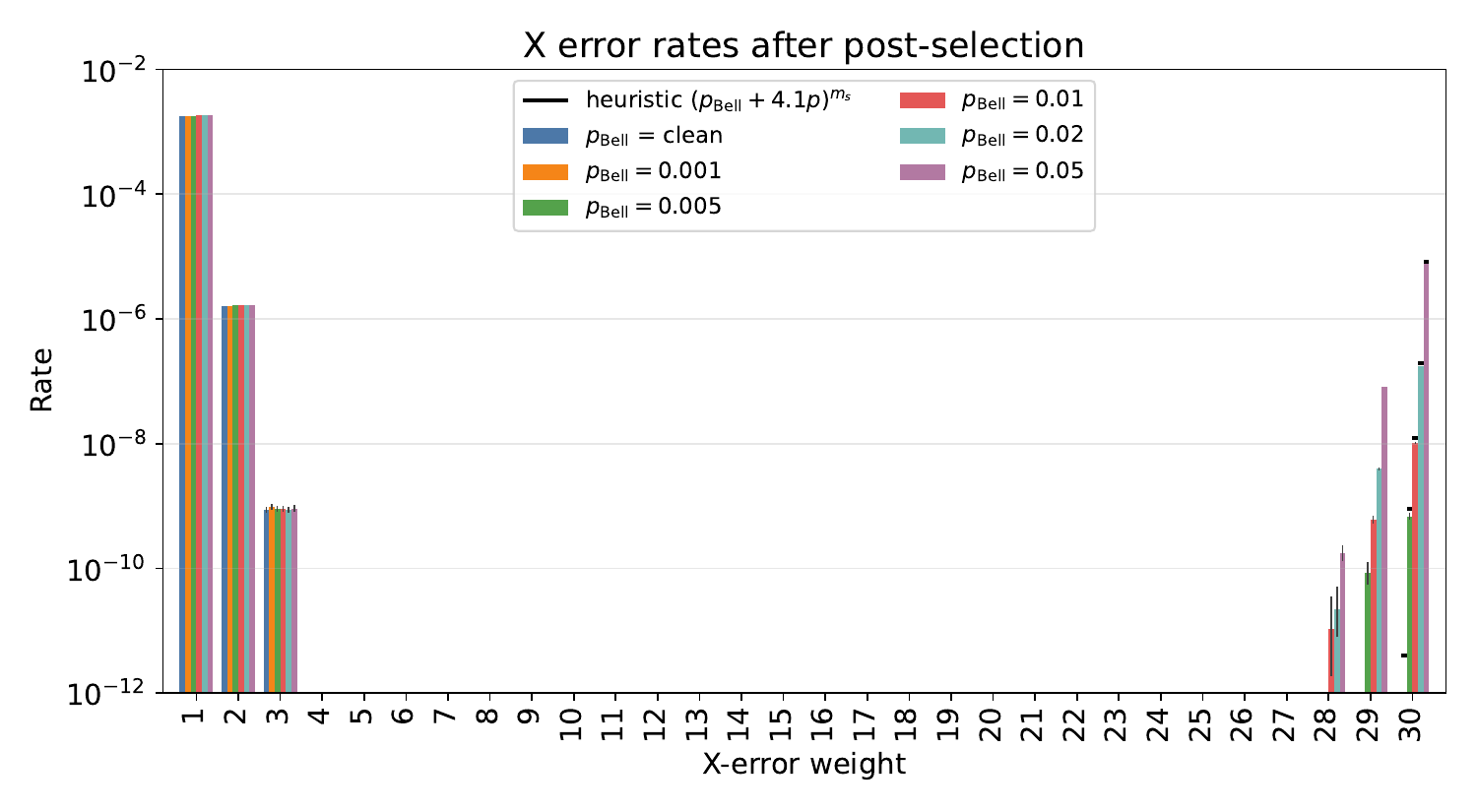}

    (b)
    
    \includegraphics[width=0.99\linewidth]{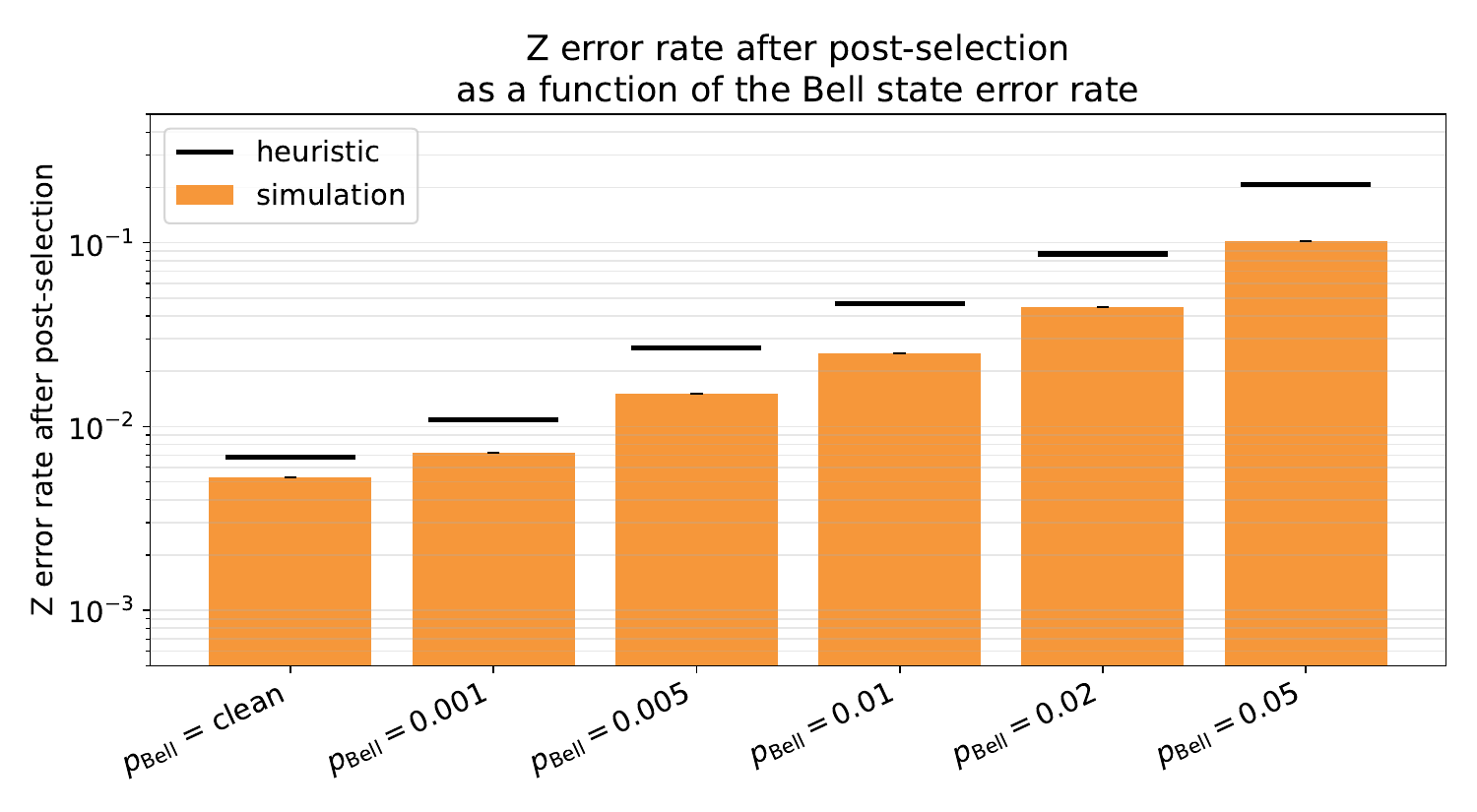}

    (c)
    
        \includegraphics[width=0.99\linewidth]{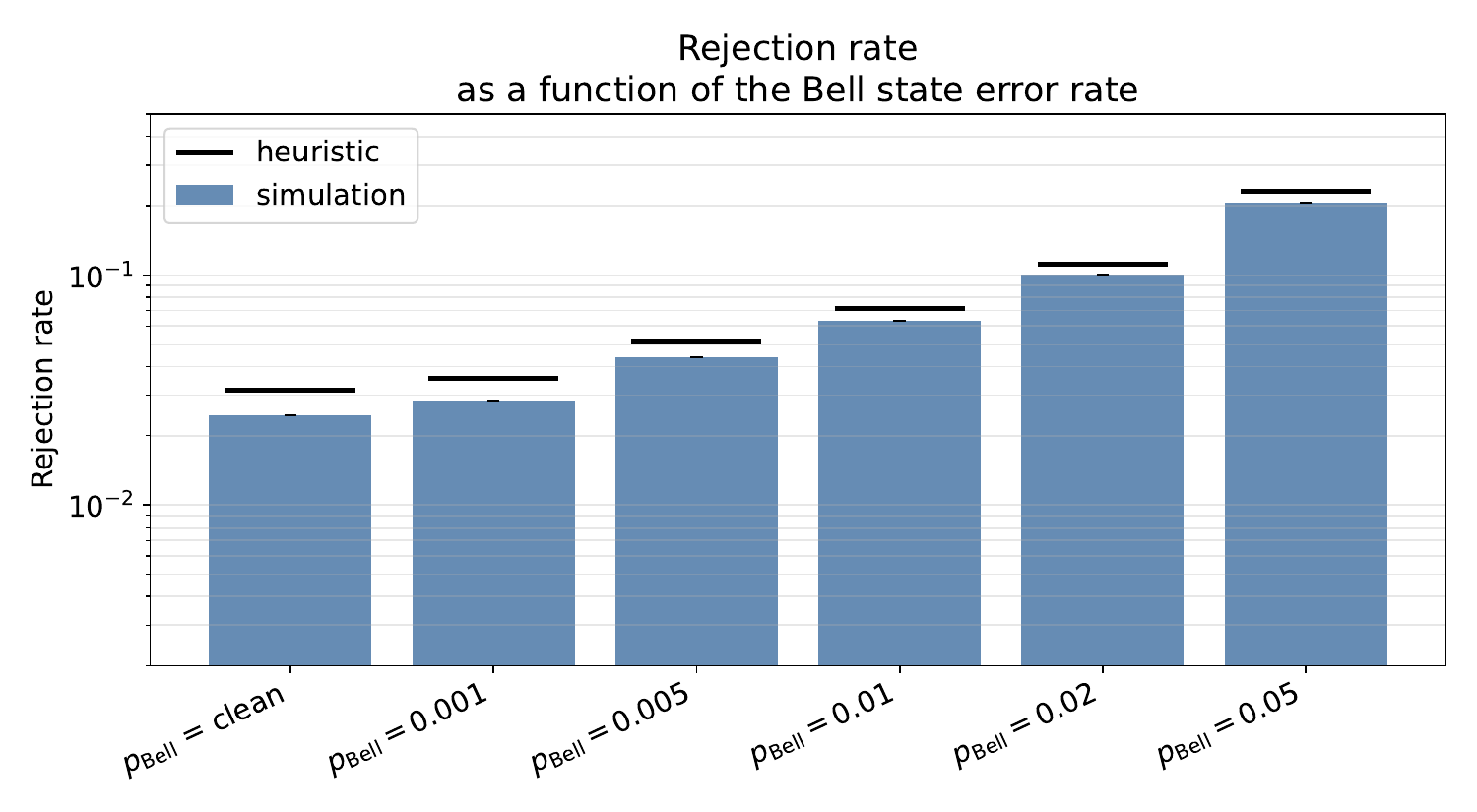}

    \caption{Impact of Bell state error on stitching two weight-30 cat states into a single weight-60 cat state using $\ms=4$ Bell states (as in \cite{tripier2026fault}). We see the impact of the Bell state error on the $X$ error rates by weight (a), $Z$ error rate (b) and rejection rate (c). Each data point represents the average over $10^{11}$ shots. Heuristic approximations are indicated in black, and are pessimistic as expected.}
    \label{fig:stitch}
\end{figure}

In this section we describe the error mechanisms for stitching two cat states $C_1$ and $C_2$ of weight $w_1$ and $w_2$ into one large cat state of weight $w=w_1+w_2$. This is done using $\ms$ Bell states to perform a $ZZ$ measurement on one qubit from $C_1$ and one qubit from $C_2$. Under ideal conditions the $ZZ$ measurements should all return the same result and the two cat states are merged into a single cat state of combined weight, $w$, up to a known $X$ correction on all qubits in $C_1$. Errors can lead to two possible scenarios: (a) either they propagate into $Z$ errors in the stitched cat state, or (b) they lead to one or more of the $ZZ$ measurements producing an incorrect result.
If some of the $ZZ$ measurement outcomes are not the same as the others, the stitched cat state is rejected. 
If all $ZZ$ measurements have errors, then the stitched cat state can have a correlated $X$ error across all qubits in $C_1$. 
If the error rate for the Bell states is $\pbell$, the last event will occur with probability at most $(\pbell+4.1p)^\ms$. The term $4.1p$ in this expression is an upper bound on the noise contribution from two two-qubit gates, one measurement and two cat qubits.
To ensure that the error probability of the measurement outcome is below $\epsilon$ we choose $\ms$ sufficiently large such that $(\pbell+4.1p)^\ms<\epsilon$. In our example $\ms=4$ is sufficient when $\pbell< 10^{-3}$ (see \cref{fig:stitch}). 
The probability of rejection is upper bounded by the probability of any error during stitching which is at most $\ms(\pbell+4.1p)$. 
The probability of a $Z$ error in the stitched cat state is at most  $wp+\ms(\pbell+2.1p)$ where we used the assumption that the error probability on each cat qubit is $p$. 
A simulation of the error rates after cat state production and stitching is given in  \cref{fig:stitch} for stitching two weight-$30$ cat states into a weight-$60$ cat state. The Bell state noise is a two-qubit depolarizing channel with noise rate $(15/8) \pbell$, which leads to slightly pessimistic simulation values in (a) and (c), and slightly optimistic values in (b) because $Y$ errors can be detected. Note that the expected SEC rounds in \cref{fig:viterbi} are calculated using the heuristic values.  
For $\pbell\le 10^{-3}$ the impact on the stitched cat state's  $X$ and $Z$ error rates and on the rejection rate is small. As we go above  $\pbell= 10^{-3}$ we see that the probability for high-weight $X$ errors becomes relatively large. This can be improved by increasing $\ms$, at the cost of higher $Z$ error rates and higher rejection rates. 

\section{Impact of stitching on Viterbi measurements} \label[appendix]{app:viterbi}

In this section we provide some heuristics for the impact of $\pbell$ on the duration of an NLM2 measurement. 

The combined rejection rate for the two weight-$w/2$ cat states during production is of order $5wp$ \cite[Table XIII]{tripier2026fault}, 
so as long as $\ms\pbell$ is small compared to  $5wp+4.1\ms p$ the contribution of $\pbell$ to the rejection rate is relatively small (see inset of \cref{fig:viterbi}). The $Z$ error rate contribution from $\pbell$ impacts the number of SECs for a Viterbi measurement, but the logical measurement duration is logarithmic in the error rate, so when $\ms\pbell < wp+2.1\ms p$ the impact is small. As we see in \cref{fig:viterbi} the impact is negligible for Q102 when $\pbell<10^{-3}$. 

At $\pbell<10^{-3}$ the average time for a Viterbi measurement is $6.3$ SECs. Note that our compiled layers require additional time for decoding which we assume is one SEC so the average logical measurement time is taken to be roughly 49.5~ms. 

\section{Distillation} \label[appendix]{app:dist}

\begin{figure}
    \centering
    \includegraphics[width=0.99\linewidth]{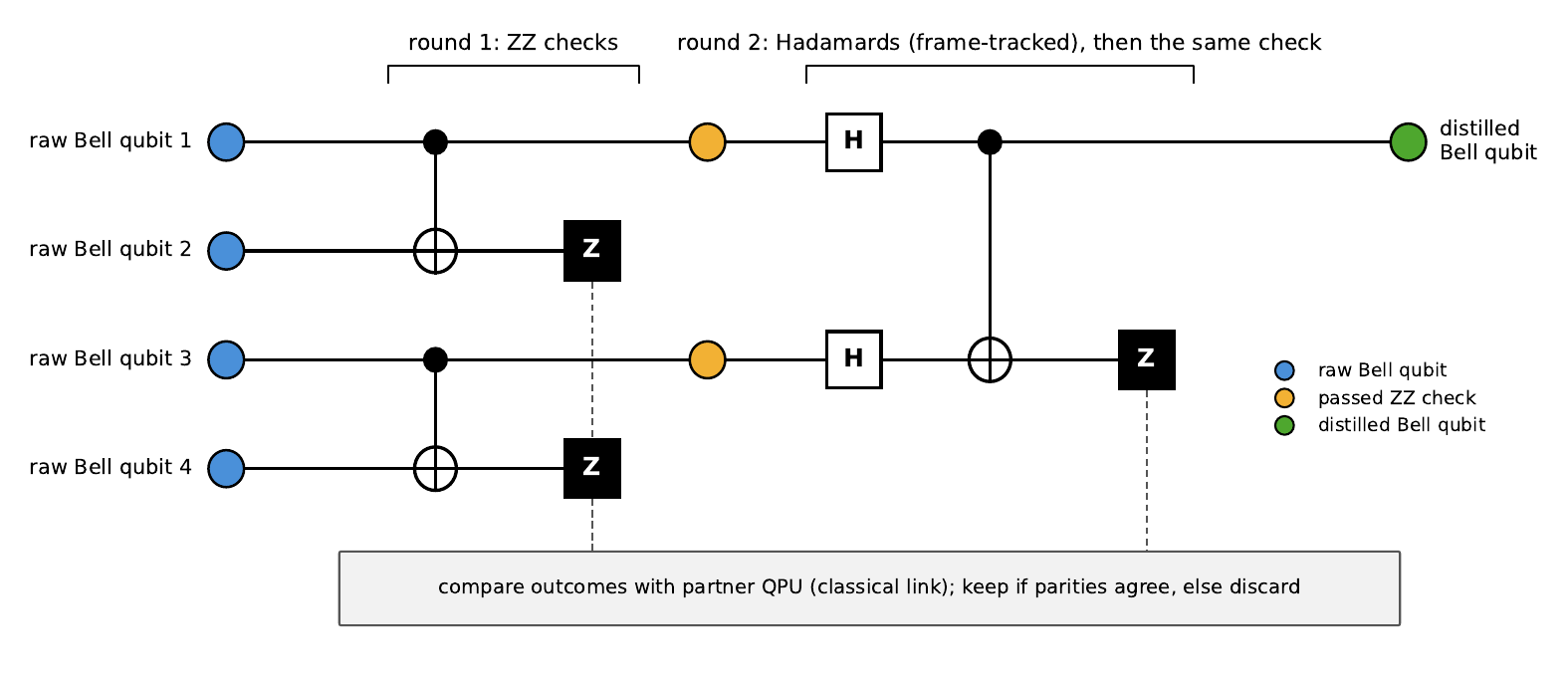}
    \caption{The DEJMPS 4:1 distillation circuit on 4 qubits in one EDU. The same circuit is used in the EDU that holds the other Bell qubits (of the same Bell states), located on a different QPU.}
    \label{fig:dejmps_circuit}
\end{figure}

\begin{figure*}
     \centering
     \includegraphics[height = \textheight ]{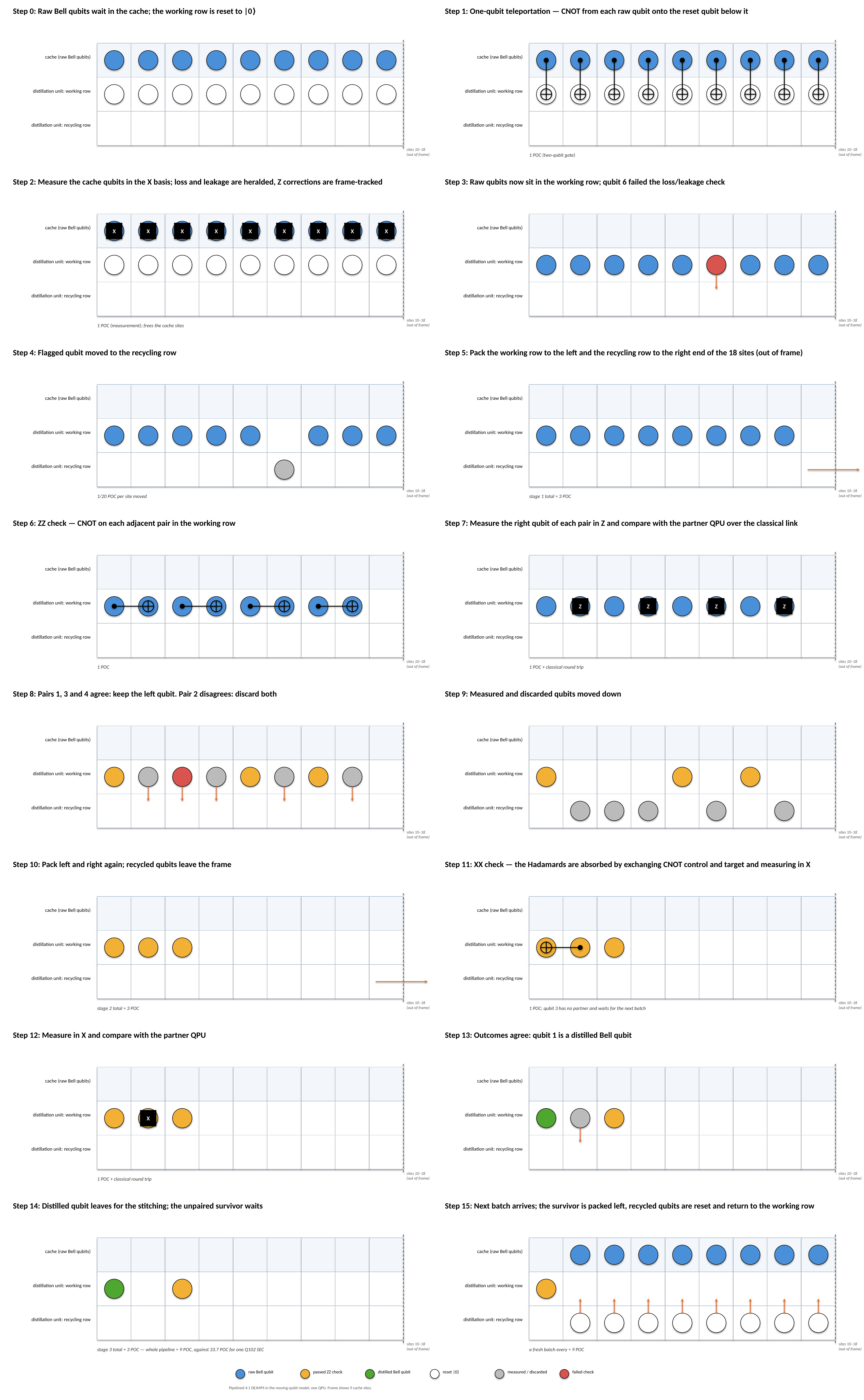}
     \caption{Moving qubit model layout for distillation. Steps 0--5 represent the one-qubit teleportation and loss/leakage check, moving the raw Bell states from the cache to the EDU. Steps 6--14 are the pipelined DEJMPS 4:1 protocol.}
     \label{fig:dist_layout}
 \end{figure*}

In this appendix we provide further details on the EDUs. We use the DEJMPS distillation protocol~\cite{deutsch1996quantum} to distill 4 raw Bell states into a single non-local Bell state (see \cref{fig:dejmps_circuit,fig:dist_layout}). 

DEJMPS \cite{deutsch1996quantum} is one of the first proposed entanglement distillation protocols and has the advantage of being simple, shallow and effective even when the number of raw Bell states is small. It consists of alternating layers of local CNOTs followed by a measurement (\cref{fig:dejmps_circuit}). If the measurements produce the same outcome, the surviving (partially distilled) Bell state moves over to the next layer which is preceded by a Hadamard; if the measurements produce different outcomes, both Bell states are discarded. The surviving Bell states in the final layer are the (distilled) non-local Bell states used for stitching. The 4:1 distillation protocol which we use consists of two layers; the 16:1 distillation protocol (needed for $\praw > 5\%$, see \cref{fig:large}(c)) requires four layers. 

In our pipelined version, surviving Bell states go to the next layer which is preceded by a Hadamard on each Bell qubit. This procedure can be laid out in the moving qubit model by considering three rows of qubits (\cref{fig:dist_layout}). The top row includes the raw Bell qubits arriving from the cache. The middle and bottom rows are part of the entanglement distillation unit and hold a total of 18 qubits, with the bottom row initially empty. 
In the first step, the qubits in the middle row are reset and initialized in $\ket{0}$, then the Bell qubits are swapped from the top to the middle row using one-qubit teleportation. This consists of a CNOT between each qubit in the top row and its adjacent qubit in the middle row, followed by an $X$-basis measurement of each qubit in the top row (which includes a loss and leakage check), and a (frame-tracked) correction in the middle row. The correction depends on the measurement outcome. Nothing for ``0'', $Z$ for ``1'' and a shift to the row below if there is a ``leakage'' or ``loss''. Qubits in the middle row are then shifted left to keep all qubits adjacent. Qubits in the bottom row are also shifted to the right end of the row. This procedure takes less than 3 POCs in the worst case. We then perform a $ZZ$ check on adjacent pairs of qubits in the middle row. This consists of a CNOT and a measurement on the right qubit in each pair (note that this happens at each QPU). If the measurement result matches the result on the corresponding Bell qubit in the other QPU, the right qubit is moved to the bottom row; if the measurements do not match, both qubits are moved down. Qubits are then shifted left or right so that they are matched in nearest-neighbor pairs. This takes another 3 POCs. This is followed by the $XX$ checks, starting with a (frame-tracked) Hadamard on surviving qubits in the middle row and the same sequence as the $ZZ$ checks. This takes another 3 POCs, giving a total of 9 POCs for the 4:1 distillation procedure. The procedure can be repeated for further distillation rounds. 
It is possible that at the end of this procedure some Bell qubits remain undistilled. They can be kept for the next round (see \cref{app:policy}). We note that there is no requirement that the top row is full at the start of the procedure. If raw Bell qubit supply is slow, the procedure can be carried out in a sequential manner. 
Note that a single SEC in Q102 consists of 33.7 POCs, so even in the event where the distillation yield is low, the process can be repeated to distill more Bell states.

\begin{figure}
    \centering
    \includegraphics[width=0.99\linewidth]{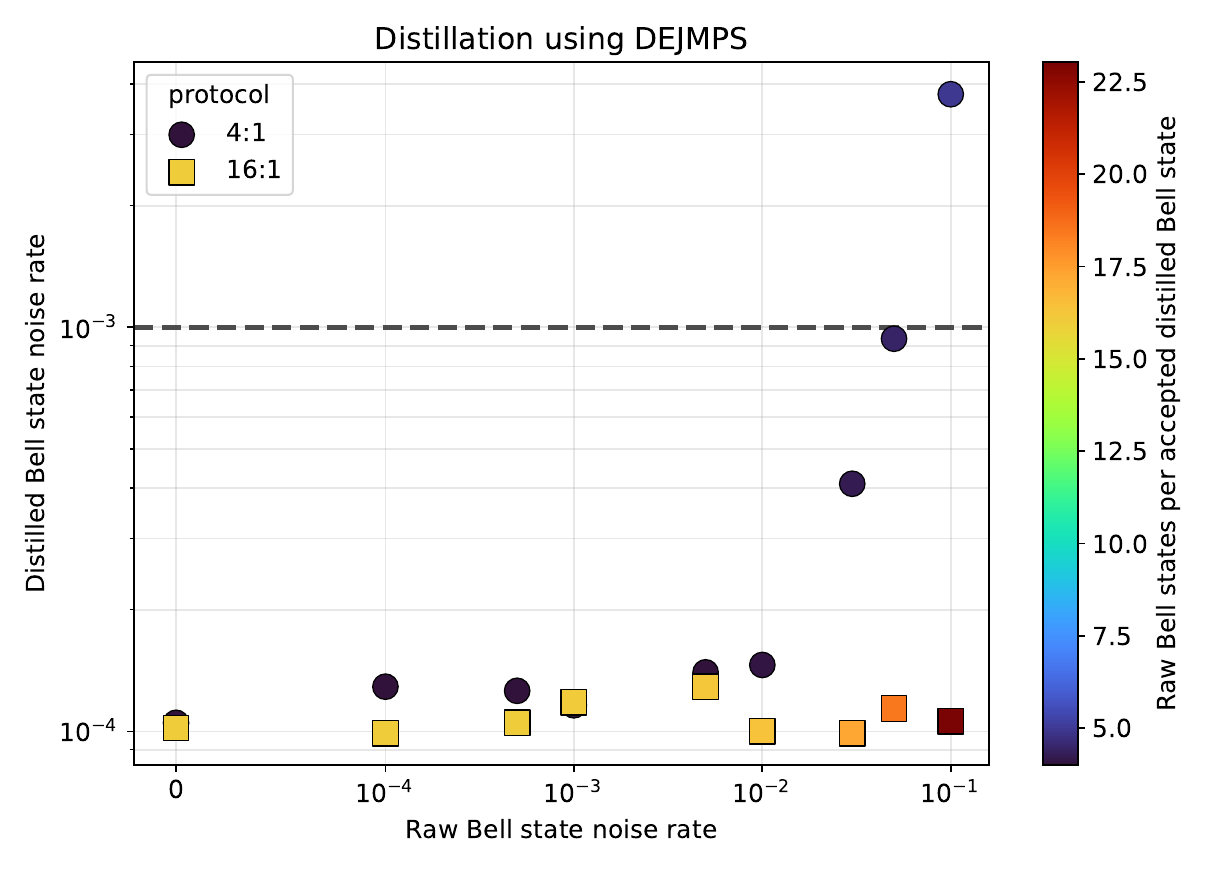}
    \caption{Distillation with the DEJMPS protocol and noisy gates. Colors represent the number of raw Bell states required on average (accounting for discarded Bell states due to rejection). The 4:1 protocol is sufficient to reach a target distilled Bell state noise rate of $10^{-3}$ as long as $\praw \le 5\% $. Note that here we take the worst error probability over $X$ and $Z$ errors rather than a depolarizing noise rate. Note also that $\pbell$ is bounded from below by $p$ due to the gates used in distillation.     }
    \label{fig:dejmps}
\end{figure}

The performance of the DEJMPS protocol with noisy gates (using the moving qubit model with $p=10^{-4}$ but no transport-related noise) is shown in  \cref{fig:dejmps}. The impact on performance is given in \cref{fig:large}(c) for a 2-QPU configuration with a 1~kHz link. 

\section{Cache and EDU policy} \label[appendix]{app:policy}
In cases where there are more than two QPUs the Bell states in the cache and EDUs need to be managed so that they are paired correctly. The NLM2 schedule is known ahead of time but the Viterbi measurements and distillation are not deterministic. As a result, the number of Bell states required and the duration of each layer have some variability. 

The entanglement network distributes raw Bell states as required by the cache. The cache stores raw Bell states according to need, using the expected number of cat-based measurement rounds as an initial guess and a demand table generated by the look-ahead window. In the simulation it is  set to look ahead for 296 SECs (corresponding to two seconds, or the idle time for raw Bell states going from an error of 3\% to 5\%). If more non-local Bell states than expected are required (due to more cat-based measurement rounds or more rejection during distillation) the non-local Bell factory will adjust by generating the required raw Bell states, and potentially resetting cache qubits to create space for new raw Bell qubits. Note that both Bell qubits belonging to the same Bell state are reset on the two QPUs.  Raw Bell states in the cache may also be reset if they are stored for longer than two seconds. Each NLM2 is assigned one EDU for its duration. The EDUs store partially distilled Bell states until the end of the current NLM2 operation. All EDU qubits are reset at the end of each layer. EDUs can execute at most three distillation passes per SEC (three full passes of all steps in \cref{fig:dist_layout}). 

Our simulation for \cref{fig:large}(d) goes through each SEC using the Viterbi measurement procedure and the distillation probabilities from \cref{fig:dejmps}. It includes idle noise, but not leakage and loss. We assume that both leakage and loss are detected during the one-qubit teleportation step. Leakage and loss detection would slightly increase the discard rate during the one-qubit teleportation step. Using the simulated average occupation time in the cache, we estimate the impact to be smaller than an equivalent 2.5\% decrease in $\rraw$ when $\rraw \ge 1$~kHz and up to 7\% at $\rraw = 100$~Hz. We fix $\pflip = 0.0126 $ for every cat-based measurement. This assumes that the cat states are weight 60  with independent depolarizing error at rate $p$ on each qubit so $\pflip = 2.1wp$ as in \cite{tripier2026fault}.  We do not simulate the stitching. The additional error from stitching would have a $<1\%$ impact on the Viterbi measurement time.  
We also include an extra SEC for decoding at the end of each layer as in \cite{tripier2026fault}. Each layer is complete one SEC after the last Viterbi measurement in that layer is done. Entanglement generation is deterministic and the Bell states are produced uniformly in time for the duration of the circuit (as long as they are requested). At each SEC the number of Bell qubits received at each Bell port is  $\tsec\rraw$, but only integer values are passed to the cache, and the remainder is accumulated at the port.  Bell qubits in the cache decohere each SEC at a rate of $p/100$ per POC. For distillation, each $ZZ$ ($XX$) check is rejected independently with probability 0.031 (0.032) at $\praw = 3\%$, rising linearly to 0.052 (0.054) at $\praw = 5\%$, where $\praw$ includes idle noise on the oldest Bell state in the check. These values are taken from the same simulation as \cref{fig:dejmps}. 
Note that the same SEC-by-SEC simulation is used in the monolithic (baseline) case. The average running time for a layer in the baseline circuit is 54.3~ms but the times are not uniform or deterministic.  It is slightly longer than the 49.5~ms which assumes uniform, average-case layers.
For the plot, we simulated each of the ten circuits once. The data points represent the mean and the error bars span the best and worst cases. 

\cref{fig:large}(c), the dashed curves in \cref{fig:large}(d) and the slowdown values in \cref{tab:nocache_k7} are calculated using the heuristic. Here each cache stores Bell qubits, but the pairs are not tracked. Bell qubits are added at $\rraw$ and depleted according to their use at each layer. Each layer takes 49.5~ms and uses 108 raw Bell qubits per NLM2 on each of the QPUs involved in that operation. 
Note that the heuristic curves use the 49.5~ms per layer value for both the monolithic (baseline) and distributed architectures.  

\section{No cache}\label[appendix]{app:nocache}

Strictly speaking the distributed WCA always requires some qubits to store raw Bell states. It is however useful to consider an edge case where the cache is ignored (\cref{tab:nocache_k7}). In this regime we see that the slowdown is not always monotonic with QPU count: more QPUs imply more NLM2 operations but those are spread over more QPUs. This is apparent in the low $\rraw$ results of \cref{tab:nocache_k7} where the worst-performing configuration is 5-QPU. The best performance is for  19-QPU  where a 1~kHz rate will result in a $1.3\times$ slowdown with the cache (\cref{fig:large} d) and $1.46\times$ with no cache (\cref{tab:nocache_k7}). 

\begin{table}
  \centering
  \small
  \vspace{10pt}
   \begin{tabular}{r | c | c | c | c | c | c}
    \hline
    & \multicolumn{5}{c|}{Slowdown at $\rraw$ } & No  slowdown \\
    QPUs & 100~Hz & 250~Hz & 500~Hz & 1~kHz & 2~kHz & rate  \\
    \hline
     2 & 12.87 & 5.56 & 3.12 & 1.90 & 1.29 & 13.3 kHz \\
     5 & 15.38 & 6.53 & 3.58 & 2.10 & 1.36 & 8.7 kHz \\
    10 & 13.07 & 5.59 & 3.10 & 1.86 & 1.23 & 4.3 kHz \\
    19 & 9.20 & 4.04 & 2.32 & 1.46 & 1.03 & 2.2 kHz \\
    \hline
  \end{tabular}
    \caption{Slowdown without a Bell cache for the ten degree-seven Heisenberg
  circuits (mean), at raw Bell state rates $\rraw$ per QPU of 100 to 2{,}000
  Hz (left), and the rate above which there is no slowdown (right).}
  \label{tab:nocache_k7}
\end{table}

\end{document}